\documentclass[10.5pt,twocolumn,a4paper]{article}

\usepackage[T1]{fontenc}
\usepackage{amsmath,mathtools,amssymb}
\usepackage{graphicx,relsize}
\usepackage{times}
\usepackage{multirow,lineno}
\usepackage{xcolor}
\usepackage{titlesec,etoolbox}
\usepackage{siunitx,booktabs,tabularx,ragged2e,threeparttable}
\usepackage[dvips]{xy}
\usepackage{microtype}
\usepackage{setspace}
\usepackage{booktabs}
\usepackage{xcolor}
\usepackage[numbers,sort&compress]{natbib}
\usepackage[colorlinks=true,
linkcolor=blue,
citecolor=blue,
urlcolor=blue]{hyperref}
\usepackage{orcidlink}
\usepackage[left=1.5cm,right=1.5cm,top=1.6cm,bottom=1.6cm]{geometry}

\titleformat{\section}
{\fontsize{10}{12}\selectfont\bfseries\raggedright} % 注意第二个参数是行距（12pt字体，18pt行距）
{\thesection.}
{0.3em}
{}
\titlespacing*{\section}{0pt}{10pt}{6pt}

\titleformat{\subsection}
{\fontsize{10}{12}\selectfont\bfseries\raggedright} % 10pt字体，15pt行距
{\thesubsection.}
{0.3em}
{}
\titlespacing*{\subsection}{0pt}{10pt}{6pt}

\titleformat{\subsubsection}
{\fontsize{10}{12}\selectfont\bfseries\itshape\raggedright}
{\thesubsubsection.}
{0.3em}
{}
\titlespacing*{\subsubsection}{0pt}{10pt}{6pt}

\title{Rare-species loss as a boundary-class transition in noisy Lotka-Volterra communities}
\author{
	Ju Kang\textsuperscript{1\orcidlink{0000-0003-3862-4065},*},
	Chengjin Chu\textsuperscript{2\orcidlink{0000-0002-0606-449X},\dag}
}
\date{}
\newcommand{\affil}[2]{%
    \textsuperscript{#1}#2%
}
\makeatletter
\renewcommand{\maketitle}{
    \begin{center}
        {\LARGE\bfseries \@title\par}
        \vspace{1em}  % 标题-作者间距
        {\normalsize \@author\par}
        \vspace{-0.3em} % 作者-机构间距
        \setlength{\parskip}{1pt}
        \@date
    \end{center}
}
\makeatother
\begin{document}
\twocolumn[{
\begin{@twocolumnfalse}
    
    % 标题页
    \maketitle
    %\thispagestyle{empty} % 首页不显示页码
    
    % 机构信息
    \begin{center}
        \affil{1}{Department of Mathematics and Physics, School of Artificial Intelligence in Medicine, Guilin Medical University, Guilin 541199, China}\\       
       \affil{2} {School of Ecology, Sun Yat-sen University, Shenzhen 518107, China}\\
        E-mail:\affil{*}{\href{mailto:112026040@glmu.edu.cn}{112026040@glmu.edu.cn}},
        \affil{\dag}{\href{mailto:chuchjin@mail.sysu.edu.cn}{chuchjin@mail.sysu.edu.cn}}\\
        
    \end{center} 
    % 摘要
           
    \begin{abstract}
     Stochasticity and interactions shape the stationary distribution of a high-dimensional ecosystem, yet fluctuation-induced rare-species loss is not captured by linear stability analyses. Here we show that a stochastic generalized Lotka-Volterra community with immigration and abundance-dependent noise admits an exactly solvable stationary species-abundance distribution (SAD) whose low-abundance tail is $P(N)\propto N^{a-1}$ with $a=2D/\sigma^{2}$. At $a=1$, i.e.\ $\sigma_c=\sqrt{2D}$, the $N=0$ boundary changes from inaccessible to accessible. This boundary-class (Feller) transition produces an abrupt loss of rare species with order-parameter exponent $\beta=1$, logarithmically corrected, and is independent of growth rates, carrying capacities and interaction statistics. Simulations of $80$-species communities collapse onto a single curve when $\sigma$ is scaled by $\sqrt{2D}$. The distribution reproduces rank-abundance data from plankton, insects and birds and describes the joint SAD-fluctuation statistics of 714 arthropod SADs and 2,202 time series. Our results identify $2D/\sigma^{2}$ as the single dimensionless number controlling both the SAD and the robustness of biodiversity to stochastic fluctuations.

        \par\vspace{0.1cm}
        %\textbf{Keywords:} Species-abundance distribution, noise, critical exponents, boundary-class transition, rare species loss
    \end{abstract}
\end{@twocolumnfalse}
}]

    \section{Introduction}\label{intro}
	How stochastic dynamics organize the abundances of many interacting species, and when they eliminate rare species, is a central problem in statistical physics and ecology. The species-abundance distribution (SAD) is a natural stationary observable: its hollow-curve form is remarkably similar across diverse ecosystems \cite{Fisher1943,Preston1948,Hubbell2001,McGill2007,Matthews2014}. Neutral theory attributes this form to demographic stochasticity, dispersal and speciation \cite{Hubbell2001,Volkov2003,Alonso2006}, whereas niche-based explanations invoke stabilizing differences in growth, competition or resource use \cite{MacArthur1957,Chesson2000,Adler2007}. Both can fit observed SADs and are asymptotically equivalent in the high-diversity limit \cite{Chisholm2010}. Mechanistic consumer-resource models likewise reproduce rank-abundance curves across taxa \cite{Kang2024,Kang2024CSF}, while metabolic trade-offs \cite{Posfai2017}, spatial nutrient competition \cite{Weiner2019}, yield heterogeneity and consumption outside a species' niche \cite{Liu2025}, higher-order interactions \cite{Kang2026CSF} and eco-evolutionary feedbacks \cite{Roy2026} modify the underlying interactions. These approaches describe SAD shape accurately, but a derivation from a community-level stochastic dynamics that links the tail exponent to the set of surviving species is missing.

	Another line of work treats speciose communities as disordered dynamical systems. For random generalized Lotka-Volterra (GLV) networks, dynamical mean-field theory (DMFT) has mapped a phase diagram with a unique coexisting equilibrium, a marginal multiple-attractor phase, and persistent fluctuations or chaos, controlled by the strength and heterogeneity of interactions \cite{Bunin2017,Barbier2018,Biroli2018}. Recent work has counted equilibria in nonreciprocal GLV \cite{Roy2023}, characterized glassy phases induced by demographic noise \cite{Altieri2021}, located the transition to chaos in consumer-resource networks \cite{Blumenthal2024}, and shown that time-correlated interactions act as an effective environmental noise that generates a large pool of very rare species \cite{Suweis2024}. In these theories the transition is driven by interaction disorder, and environmental stochasticity enters at most as a simple additive term.

	Stochasticity can instead change the class of the zero-abundance boundary itself. Demographic and environmental noise modify extinction risk \cite{Lande1993,Xue2017}, and the diffusion approximation maps a single population to a stochastic process whose survival is controlled by the competition between noise and the processes that rescue small populations \cite{Ovaskainen2010,Horsthemke1984}. For birth-death-immigration diffusions, the boundary at zero is classified by a single dimensionless ratio: it is inaccessible (entrance) when $2D/\sigma^{2}\ge1$ and accessible (regular) when $2D/\sigma^{2}<1$ \cite{Feller1951,Karlin1981}. Yet the community-level consequence remains unclear: what happens to the SAD and to the fraction of species that survive when the boundary of every species changes class simultaneously?

	Here we study a stochastic GLV community with immigration and abundance-dependent noise. The noise amplitude vanishes as $\sqrt{N}$ at low abundance (the demographic-noise limit of birth-death processes) and saturates at high abundance, representing environmental fluctuations. Using a DMFT for random interactions, we reduce the community to an effective single-species diffusion and solve its stationary Fokker-Planck equation exactly. The resulting SAD has a boundary layer $N^{a-1}$, a power-law body and an exponential cutoff; the exponent $a=2D/\sigma^{2}$ controls the low-abundance behaviour, and at $a=1$ ($\sigma_c=\sqrt{2D}$) the boundary changes from inaccessible to accessible, producing a sharp loss of rare species. We derive $\beta=1$ with a logarithmic correction, verify the SAD and the $\sigma_c\propto\sqrt{D}$ law in simulations, and test the predictions against rank-abundance data and long-term arthropod surveys.

    \section{Results}
   \subsection{Model and effective single-species dynamics}\label{Model}
\begin{figure}[ht]
    	 \centering
    	\includegraphics[width=\columnwidth]{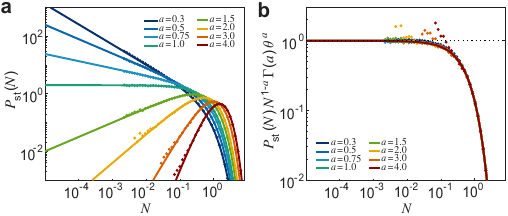}
    	\caption{Exact stationary SAD and its scaling collapse. (a) Stationary SAD of the boundary-layer process for eight values of $a=2D/\sigma^{2}$ between $0.3$ and $4$. Solid lines: exact Gamma density from Eq.~\eqref{eq:sad} with $\varphi^2=N$; symbols: Euler-Maruyama simulation of Eq.~\eqref{eq:eff} in the boundary-layer limit ($\sigma=1$, $\varphi^2=N$, $A=0$). The low-abundance slopes are $a-1$ by construction. (b) Rescaling by $N^{1-a}$ collapses all eight distributions onto one curve. Fitting $\ln P+N/\theta$ against $\ln N$ recovers $a-1$ to within $0.2$ for all values. See SM Sec.~\ref{Appendix4}-\ref{Appendix5} for simulation details.}
    	\label{fig:sad}
    \end{figure}

\begin{figure}[t]
     	\centering
     	\includegraphics[width=\columnwidth]{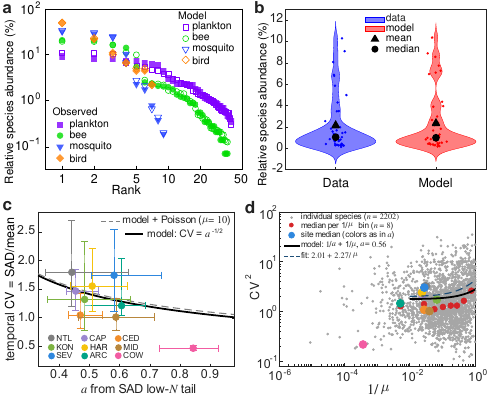}
     	\caption{Model-data comparison. (a) Rank-abundance distributions of four empirical communities, such as marine bacterioplankton ($S=39$) \cite{Fuhrman2008}, bees ($S=28$) \cite{Roswell2021}, mosquitoes ($S=9$) \cite{Crossley2020}, and birds ($S=7$) \cite{BirdsOfTheWorld}, compared with simulations of Eq.~\eqref{eq:model}. (b) Relative-abundance distributions for the plankton sample \cite{Fuhrman2008} (blue) and the model (red); triangles and circles mark means and medians. (c) SAD exponent $a_{\rm SAD}$ versus temporal CV for 9 LTER sites \cite{Crossley2020}; solid line, model $\mathrm{CV}=a^{-1/2}$; dashed line, with Poisson sampling at $\mu=10$. (d) $\mathrm{CV}^{2}$ versus $1/\mu$ for 2,202 species time series (gray), medians in eight bins (red), and site medians (colors as in (c)); solid line, model $1/a+1/\mu$ with $a=0.56$; dashed line, fit $2.01+2.27/\mu$. See SM for details.}
     	\label{fig:global}
     \end{figure}

   We consider $S$ species with abundances $N(t)=(N_1,\dots,N_S)^{T}$ that follow the stochastic generalized Lotka-Volterra (GLV) model in the It\^o sense
    \begin{equation}
    	dN_i=\Big[\frac{r_i}{K_i}N_i\Big(K_i-\sum_{j=1}^{S}\alpha_{ij}N_j\Big)+D_i\Big]dt
    	+\sigma_i\,\varphi(N_i)\,dW_i,
    	\label{eq:model}
    \end{equation}
    where $r_i$ is the intrinsic growth rate, $K_i$ the carrying capacity, $\alpha_{ij}$ the competitive effect of species $j$ on $i$, $D_i\ge 0$ the immigration (basal growth) rate, $\sigma_i$ the noise strength and $W_i(t)$ independent standard Wiener processes. All species share the same parameter values; in the single-species reduction of Fig.~\ref{fig:sad} we therefore write $r$, $K$, $D$ and $\sigma$ without subscripts, with $D_i=D$ and $\sigma_i=\sigma$ for all $i$, whereas the community simulations of Figs.~\ref{fig:phase}-\ref{fig:global} use the subscripted $r_i$, $K_i$, $D_i$ and $\sigma_i$. The diffusion function
    \begin{equation}
    	\varphi(N_i)=
    	\begin{cases}
    		\sqrt{N_i}, & 0\le N_i<1,\\[2pt]
    		1, & N_i\ge 1,
    	\end{cases}
    	\label{eq:phi}
    \end{equation}
    makes the noise demographic-like at low abundance (it vanishes at $N=0$, so that extinction is not noise-driven from below zero) and saturating at high abundance. Eq.~\eqref{eq:model} is the standard stochastic GLV model used in community ecology \cite{Bunin2017,Barbier2018}, augmented by immigration and by the state-dependent noise \eqref{eq:phi}. The Eq. \eqref{eq:phi} is the simplest non-negative diffusion that interpolates between the demographic limit $\varphi\propto\sqrt{N}$ and a constant environmental noise.

    Interactions are quenched Gaussian random variables with mean $\mu_0$ and standard deviation $\sigma_0$, independent of $S$; higher cumulants vanish. In the DMFT it is convenient to use the scaled parameters $\mu=S\mu_0$ and $\sigma_\alpha=\sigma_0\sqrt{S}$, in terms of which Eqs.~\eqref{eq:eff} and \eqref{eq:A} keep their standard form. In the thermodynamic limit $S\to\infty$ the species decouple (DMFT) and a representative species obeys the effective It\^o equation (see Supplemental Material (SM) Sec.~\ref{Appendix1})
    \begin{equation}
    	dN=\Big[\tilde r N+D-\frac{r\alpha_0}{K}N^{2}\Big]dt
    	+\sqrt{\sigma^{2}\varphi^{2}(N)+A N^{2}}\;dW,
    	\label{eq:eff}
    \end{equation}
    with $\tilde r=r(1-\mu m/K)$, $m=\langle N\rangle$, $\alpha_0$ the intraspecific
    competition coefficient, and
    \begin{equation}
    	A=\sigma_\alpha^{2}\Big(\frac{r}{K}\Big)^{2}\langle N^{2}\rangle .
    	\label{eq:A}
    \end{equation}
    The term $AN^{2}$ is the noise generated by the interaction heterogeneity; it dominates the environmental noise at large abundance. In the absence of interaction heterogeneity ($\sigma_\alpha=0$; note that $\sigma_\alpha$ is the standard deviation of the interaction coefficients, not the environmental noise strength $\sigma$), Eq.~\eqref{eq:eff} reduces to a single-species diffusion, while for $A>0$ each species experiences a fluctuating effective competition pressure. The two noise sources are independent: one is external and multiplicative in $\varphi(N)$, the other is internal and generated by the collective abundance fluctuations.

    The stationary distribution of Eq.~\eqref{eq:eff} follows from the
    Fokker-Planck equation (see SM Sec.~\ref{Appendix2}),
    \begin{equation}
    	P_{\rm st}(N)=\frac{\mathcal{N}}{g^{2}(N)}
    	\exp\!\Big(2\int^{N}\frac{f(x)}{g^{2}(x)}dx\Big),
    	\label{eq:sad}
    \end{equation}
    where $f(N)=\tilde rN+D-r\alpha_0N^{2}/K$ and
    $g^{2}(N)=\sigma^{2}\varphi^{2}(N)+AN^{2}$, and $\mathcal N$ normalizes
    $\int_0^\infty P_{\rm st}dN=1$. Eq.~\eqref{eq:sad} is exact for the effective process \eqref{eq:eff}; the approximations are the DMFT decoupling and the Markov replacement of the coloured interaction noise by a white noise of matching strength (see SM Sec.~\ref{Appendix2}). For $N\ll1$ one has $\varphi^{2}=N$ and
    $g^{2}\simeq\sigma^{2}N$, so that
    \begin{equation}
    	P_{\rm st}(N)\simeq \mathcal{N}'\,N^{\,a-1},\qquad a\equiv\frac{2D}{\sigma^{2}},
    	\qquad N\to0.
    	\label{eq:tail}
    \end{equation}
    At large abundance, $g^{2}\simeq AN^{2}$ and $P_{\rm st}(N)\propto N^{2\tilde r/A-2}\exp[-2r\alpha_0N/(AK)]$, so the SAD consists of the boundary layer \eqref{eq:tail}, an intermediate power-law regime with exponent $2\tilde r/A-2$, and an exponential cutoff at $N\sim AK/(2r\alpha_0)$. The body exponent is a second independent prediction, controlled by the ratio of the mean growth rate to the interaction-induced noise.

    We first test the exact stationary solution \eqref{eq:sad} against simulations of the boundary-layer process. Fig.~\ref{fig:sad}a shows the theoretical SAD for eight values of $a$ between $0.3$ and $4$, together with histograms of Euler-Maruyama trajectories of the same process, normalized to probability densities. The low abundance tail follows the predicted power law over more than three decades in $N$, and rescaling by $N^{1-a}$ collapses all distributions onto a single curve (Fig.~\ref{fig:sad}b), confirming that $a$ is the only relevant exponent. The fitted slopes recover $a-1$ to within $0.2$ for all eight values, so the exact solution is the stationary law of the effective process.

    \subsection{Boundary-class transition}\label{Boundarytransition}
    Eq.~\eqref{eq:tail} shows that the behaviour of the SAD near $N=0$ is controlled by the single number $a=2D/\sigma^{2}$ (see SM Sec.~\ref{Appendix3}). The classification of the boundary $N=0$ for the diffusion Eq. \eqref{eq:eff} is the classical Feller criterion \cite{Feller1951,Karlin1981}: the boundary is inaccessible (entrance) when $a\ge1$, and accessible (regular) when $0<a<1$. At $a=1$ the two regimes meet
    \begin{equation}
    	\sigma_c=\sqrt{2D}.
    	\label{eq:sigmac}
    \end{equation}
    For $\sigma<\sigma_c$ the density vanishes as $N\to0$ and rare species are protected: a species that becomes rare experiences a positive drift $D$ and cannot reach zero. For $\sigma>\sigma_c$ the density diverges as $N\to0$, the boundary layer carries a large fraction of the probability, and rare species are repeatedly driven to zero, where they are removed by any finite extinction threshold. The surviving fraction $\phi$ is therefore the natural order parameter, with $\phi\simeq1$ in the protected phase and $\phi\to\phi_0$ in the endangered phase, where $\phi_0$ is the fraction of deterministically viable species. The phases are separated by the universal line \eqref{eq:sigmac}, independent of growth rate, carrying capacity and interaction statistics.

    The transition is a boundary-class (Feller) transition, and its critical behaviour follows from the exact tail \eqref{eq:tail}. Define the fraction of species below a small detection threshold $\epsilon$,
    \begin{equation}
    	\phi_{<}(\epsilon)=\int_0^{\epsilon}P_{\rm st}(N)dN
    	\simeq \frac{\mathcal{N}'}{a}\,\epsilon^{\,a},
    	\label{eq:philess}
    \end{equation}
    so that the surviving fraction is $\phi=1-\phi_{<}$. Defining $a=1-\eta$ with $\eta=1-2D/\sigma^{2}$ and expanding around $\eta=0$,
\begin{equation}
	\phi(\sigma)-\phi(\sigma_c)
	=-\mathcal{N}'\epsilon\,\eta\,\ln\frac{1}{\epsilon}+O(\eta^{2}),
	\label{eq:beta}
\end{equation}
   which is linear in $\sigma_c-\sigma$ because $da/d\sigma|_{\sigma_c}\neq0$ implies $\eta\propto(\sigma_c-\sigma)$. The order parameter exponent is therefore $\beta=1$, with a logarithmic correction $\epsilon\ln(1/\epsilon)$ characteristic of a marginal (upper critical dimensional) transition. The exponent $a$ is itself a continuously varying boundary exponent: $a=2D/\sigma^{2}$, below unity in the endangered phase and above it in the protected phase.
    \begin{figure}[t]
   	\centering
   	\includegraphics[width=\columnwidth]{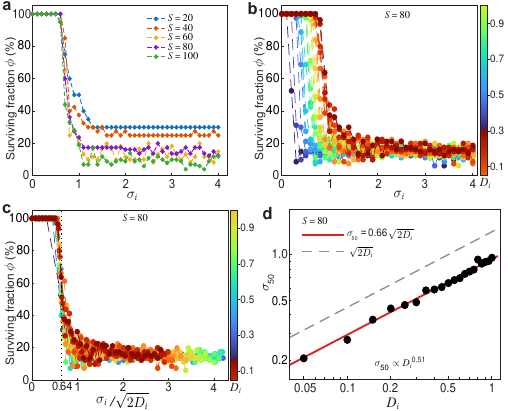}
   	\caption{Boundary-class transition and its scaling collapse. (a) Surviving fraction $\phi$ versus noise strength $\sigma_i$ for communities with $S=20,40,60,80,100$; curves nearly coincide for $S\ge40$, with a small finite-size shift at $S=20$. (b) $\phi$ versus $\sigma_i$ for multiple immigration rates ($D_i=0.05$--$1.0$). (c) The same data versus $\sigma_i/\sqrt{2D_i}$ collapse onto one curve, so the transition depends only on $\sigma_i^{2}/(2D_i)$. (d) $\sigma_{50\%}$ (where $\phi=1/2$) versus $D_i$; the line is $\sigma_{50\%}=0.66\sqrt{2D_i}$, i.e.\ $\sigma_{50\%}\propto D_i^{1/2}$. See SM Sec.~\ref{Appendix4}-\ref{Appendix5} for simulation details.}
   	\label{fig:phase}
   \end{figure}

	We now simulate the full community, Eq.~\eqref{eq:model}, to test whether this transition survives when all species fluctuate and interact. The parameter set is in the strongly competitive regime $\mu_0S\gg1$, where the deterministic community is dominated by a few core species and a long tail of rare species sustained by immigration, precisely where the boundary layer \eqref{eq:tail} is exposed. Figs.~\ref{fig:phase}a,~\ref{fig:survivingS3D} shows that the transition is not a finite-size artifact: $\phi(\sigma_i)$ is essentially independent of $S$ for $S\ge40$, with only the smallest community ($S=20$) showing a slightly higher plateau, so the coexistence ratio is already $S$ independent at moderate $S$.

	Figs.~\ref{fig:phase}b,~\ref{fig:surviving3D} shows the surviving fraction $\phi(\sigma_i)$ for multiple immigration rates $D_i=0.05$ to $1$. In each case $\phi$ stays at unity well below $\sigma_c$, drops sharply in a narrow interval, and saturates at $\phi_0\simeq0.15$. Plotted against $\sigma_i/\sqrt{2D_i}$, the multiple curves collapse onto one (Fig.~\ref{fig:phase}c): neither $D_i$ nor $\sigma_i$ enters separately, only the combination $\sigma_i^{2}/(2D_i)$ matters. The critical strength from the $\phi=1/2$ crossing obeys
	\begin{equation}
		\sigma_{50\%}(D_i)=c\,\sqrt{2D_i},
		\label{eq:law}
	\end{equation}
	with $c\simeq0.66$ over a factor of 14 in $D_i$ (Fig.~\ref{fig:phase}d). The ideal Feller criterion \eqref{eq:sigmac} corresponds to $c=1$; the measured $c<1$ reflects the finite extinction threshold, which places the effective boundary inside the boundary layer. The exponent $1/2$, i.e.\ $\sigma_{50\%}\propto D_i^{1/2}$, is the parameter-free prediction and is satisfied within the resolution of our scan.
	    \begin{figure}[t]
		\centering
		\includegraphics[width=0.95\columnwidth]{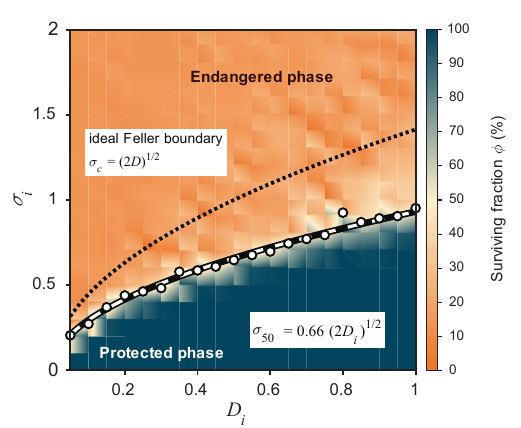}
		\caption{Global phase diagram in the $(D_i,\sigma_i)$ plane. Color: measured $\phi$ on a $20\times41$ grid (same protocol as Fig.~\ref{fig:phase}b; $\epsilon=10^{-2}$; $\sigma_i\le2$ shown). The dashed line is the measured $50\%$ crossing $\sigma_{50}=0.66\sqrt{2D_i}$; the dotted line is the ideal Feller boundary $\sigma_c=\sqrt{2D_i}$. The protected phase ($\phi\simeq1$) lies below the boundary and the endangered phase ($\phi\simeq15\%$) above it; the gap is the finite-threshold shift.}
		\label{fig:phasediagram}
	\end{figure}

    Unlike the disorder-driven transitions of random GLV theory, where interaction heterogeneity destabilizes the interior equilibrium \cite{Bunin2017,Biroli2018,Roy2023}, here the interaction matrix is fixed and only the boundary condition at $N=0$ changes. At $\sigma=\sigma_c$ the rare-species boundary layer changes from reflecting to absorbing, and the community abruptly loses the species maintained by immigration rather than by their own growth, so the surviving set becomes the deterministically viable core. This is why the transition is invisible in the mean abundance, dominated by core species (Fig.~\ref{fig:phase}b), but sharp in $\phi$.

    The global phase diagram in Fig.~\ref{fig:phasediagram} summarizes these results: the measured $\phi(D_i,\sigma_i)$ crosses from the protected phase ($\phi\simeq1$) to the endangered plateau ($\phi\simeq0.15$) at $\sigma_{50}=0.66\sqrt{2D_i}$, slightly below the ideal Feller boundary $\sigma_c=\sqrt{2D_i}$; the gap is the finite-threshold shift.
   \subsection{Comparison with empirical data}\label{data}
   The rank-abundance curves of ecological communities follow a characteristic hollow-curve shape across a broad range of taxa and habitats \cite{Fuhrman2008,Roswell2021,Crossley2020,BirdsOfTheWorld}. We simulated four communities that differ in taxon and span more than a factor of five in richness: marine bacterioplankton ($S=39$), bees ($S=28$), mosquitoes ($S=9$), and birds ($S=7$). For each community the simulated  rank-abundance curves agree with the observed ones over the full range (Fig.~\ref{fig:global}a); for the plankton sample the relative-abundance distributions have the same mean and median (Fig.~\ref{fig:global}b), and for all communities the Shannon diversity is comparable and a Kolmogorov-Smirnov test does not reject the null of identical distributions ($P>0.05$; Fig.~\ref{fig:timeseriesSM}). Because each community uses its own parameter set, this establishes shape reproducibility rather than a zero-parameter prediction. At the community level, Fig.~\ref{fig:globalphase} extends this comparison to individual LTER samples; with a per-sample parameter set, the simulated distributions reproduce the observed ones across years. Fig.~\ref{fig:global}c-d then test the joint prediction that one exponent controls both the SAD tail and the temporal fluctuations, using 714 LTER arthropod SADs and 2,202 species time series \cite{Crossley2020}. The SADs give $a_{\rm SAD}=0.56$ (IQR $0.44$--$0.69$); the time series give median $\mathrm{CV}=1.13$ ($a\simeq0.79$), agreeing within a factor of two at eight of nine sites (Fig.~\ref{fig:global}c). The $\mathrm{CV}^{2}$--$1/\mu$ relation shows the predicted plateau at large $\mu$ and the $1/\mu$ rise at small $\mu$ (Fig.~\ref{fig:global}d), with fitted slope $2.3$, above the Poisson value.
    \section{Discussion}\label{Discussion}
	We have shown that the stationary statistics of a stochastic GLV community are organized by a boundary-class transition at $\sigma_c=\sqrt{2D}$. The exact stationary distribution has a low-abundance tail $P(N)\propto N^{a-1}$ with $a=2D/\sigma^{2}$; at $a=1$ the $N=0$ boundary changes from inaccessible to accessible. The transition is not a linear instability: the interior equilibrium remains stable on both sides, with the interaction matrix, growth rates and carrying capacities fixed, but the Feller class of the zero-abundance boundary changes.

	The result places the SAD in the same conceptual framework as the phase transitions of random GLV theory, but on a different axis. There the control parameter is interaction heterogeneity $\sigma_\alpha$, and the transition is between a unique equilibrium, a marginal glassy phase and chaos \cite{Bunin2017,Biroli2018,Altieri2021,Blumenthal2024}. Here the control parameter is $2D/\sigma^{2}$; the transition separates an entrance boundary, which protects rare species, from a regular boundary, which absorbs them. The two axes are not exclusive; a natural extension is a two-parameter phase diagram in $(\sigma_\alpha,2D/\sigma^{2})$.

	The exponent $a$ also connects to the classical descriptions of SAD shape. As $D\to0$, $a\to0$ and $P(N)\sim N^{-1}$, the continuum counterpart of Fisher's log series \cite{Fisher1943}; intermediate $0<a<1$ produce an excess of rare species, qualitatively the large pool reported for GLV communities with annealed disorder \cite{Suweis2024}, whereas $a>1$ depletes the boundary layer. The number $a$ thus interpolates between the classical neutral limit and a rare-species-depleted community. It is also an observable: $a$ can be estimated from the low-abundance tail and independently from temporal CV, diagnosing the transition without separately measuring $D$ and $\sigma$. The transition further predicts $\sigma_c\propto\sqrt{D}$ and collapse of $\phi$ against $\sigma/\sqrt{2D}$ (Fig.~\ref{fig:phase}c).

	Stochastic GLV phase diagrams with sparse symmetric interactions and demographic noise exhibit a multiple-attractor phase controlled by temperature and graph topology \cite{Tonolo2026}, while interaction- and resource-based phase diagrams \cite{Hu2022,Liu2025}, heterogeneity- or diffusion-driven coexistence \cite{Perc2007,Wang2024}, and higher-order interactions that shape tree diversity across latitudes \cite{Li2026} organize diversity along other axes; the boundary axis $2D/\sigma^{2}$ is orthogonal to them.

	A closely related theory is the resource-consumer model~\cite{Liu2025}, in which species grow on explicit resources with growth matrix $G$ and consumption matrix $C$, and yield heterogeneity ($G\neq C$) means that species consume resources that contribute little to their own growth. As the correlation between $G$ and $C$ decreases, a feasible coexistence fixed point loses linear stability and the community enters a regime of alternative stable states, limit cycles or chaos; the threshold is set by this correlation and the species-to-resource ratio $N_S/N_R$, and the fraction of surviving species falls beyond it. Our transition differs in mechanism and observable: the interior equilibrium remains stable on both sides, and only the zero-abundance boundary $N=0$ changes class at $2D/\sigma^2=1$, reshaping the SAD tail without destabilizing the core.

	Together, these results establish $2D/\sigma^{2}$ as the single dimensionless number that controls both the shape of the SAD and the robustness of biodiversity to stochastic fluctuations. The same exponent sets the low-abundance tail, the surviving fraction, and the collapse against $\sigma/\sqrt{2D}$, while the ideal criterion $\sigma_c=\sqrt{2D}$ is independent of growth rates, carrying capacities and interaction statistics. The noise is demographic-like at low abundance and saturated at high abundance, and the boundary-class criterion depends only on its low-abundance $\sqrt{N}$ limit. The transition is therefore invisible in the mean abundance, which is dominated by core species, but decisive for the rarest species; it links the classical hollow-curve SAD to the boundary-class transition.

	\section*{Acknowledgments}
    J.K. supported by the Research Initiation Special Project of Guilin Medical University (20501026045). C.C. supported by the Fundamental and Interdisciplinary Disciplines Breakthrough Plan of the Ministry of Education of China (JYB2025XDXM902), and the National Natural Science Foundation of China (32525006, 32330064). 
    \section*{Author contributions}
    J.K. and C.C. conceived the project and planned the study. All authors supervised the study, carried out the theoretical analysis and numerical simulations, analyzed the simulation results, and wrote the paper.
     
    \section*{Competing interests}
    The authors declare that they have no known competing financial interests or personal relationships that could have appeared to influence the work reported in this paper.
    
    \section*{Data and code availability}
    The data are derived from published literature.

    \clearpage
    \onecolumn
    \appendix
    \section*{Supplementary Materials}                
    \renewcommand{\thesection}{\arabic{section}}
    \setcounter{section}{0}             
    \renewcommand{\theequation}{S\arabic{equation}}
    \setcounter{equation}{0}
    \setcounter{figure}{0}    
    \renewcommand\thefigure{S\arabic{figure}}
\renewcommand{\theHfigure}{S\arabic{figure}}
\renewcommand{\theHequation}{S\arabic{equation}}

    \section{Dynamical mean-field reduction}\label{Appendix1}
    We start from the stochastic generalized Lotka-Volterra (GLV) model
    \begin{equation}
    	dN_i=\Big[r_iN_i\Big(1-\frac{1}{K_i}\sum_j\alpha_{ij}N_j\Big)+D_i\Big]dt
    	+\sigma_i\varphi(N_i) dW_i,
    	\qquad i=1,\dots,S,
    \end{equation}
    with the same parameters for all species and $\varphi(N)=\sqrt{N}$ for $N<1$ and
    $\varphi(N)=1$ for $N\ge1$. Since all species share the same values, we write $r$, $K$, $D$ and $\sigma$ for the common rates below. The interactions are quenched Gaussian variables with
    \begin{equation}
    	\overline{\alpha_{ij}}=\frac{\mu}{S},\qquad
    	\overline{\alpha_{ij}\alpha_{kl}}-\overline{\alpha_{ij}}\,\overline{\alpha_{kl}}
    	=\frac{\sigma_\alpha^{2}}{S}\delta_{ik}\delta_{jl},
    \end{equation}
    where the overline denotes the average over the disorder. Here $\mu$ and $\sigma_\alpha$ are the scaled parameters used in the DMFT, with $\mu=S\mu_0$ and $\sigma_\alpha=\sigma_0\sqrt{S}$; the simulations draw each $\alpha_{ij}$ with mean $\mu_0$ and standard deviation $\sigma_0$ for Simulation details.
    
    Following the Martin-Siggia-Rose construction~\cite{Martin1973,DeDominicis1976}, the generating functional is
    \begin{equation}
    	\mathcal{Z}[\psi]=\int\prod_i\mathcal{D}N_i\mathcal{D}\hat N_i\,
    	\exp\Big(-\mathcal{S}_{\rm MSR}+\sum_i\int dt\,\psi_iN_i\Big),
    \end{equation}
    with
    \begin{equation}
    	\mathcal{S}_{\rm MSR}=\sum_i\int dt\Big[-i\hat N_i\big(\dot N_i-rN_i-D\big)
    	+\frac{\sigma^2}{2}\varphi^2(N_i)\hat N_i^2\Big]
    	+\sum_{ij}\alpha_{ij}A_{ij},
    \end{equation}
    and $A_{ij}=(r/K)\int dt\,N_i(t)\,i\hat N_i(t)\,N_j(t)$.
    Averaging over the Gaussian disorder gives
    \begin{equation}
    	\overline{\mathcal{Z}}=\int\prod_i\mathcal{D}N_i\mathcal{D}\hat N_i\,
    	\exp\Big(-\mathcal{S}_{\rm eff}+\sum_i\int dt\,\psi_iN_i\Big),
    \end{equation}
    in which
    \begin{equation}
    	\begin{aligned}
    		\mathcal{S}_{\rm eff}
    		={}& \sum_i\int dt\Big[-i\hat N_i(\dot N_i-rN_i-D)
    		+\frac{\sigma^2}{2}\varphi^2\hat N_i^2\Big] \\
    		&-\mu\frac{r}{K}\sum_i\int dt\,X_i(t)m(t) \\
    		&-\frac{\sigma_\alpha^{2}}{2}\Big(\frac{r}{K}\Big)^{2}
    		\sum_i\int dt_1dt_2\,
    		X_i(t_1)X_i(t_2)C(t_1,t_2),
    	\end{aligned}
    \end{equation}
    where $X_i=N_i\,i\hat N_i$, $m(t)=S^{-1}\sum_jN_j(t)$ and
    $C(t_1,t_2)=S^{-1}\sum_jN_j(t_1)N_j(t_2)$. The action is additive over species, so
    the functional integral factorizes into $S$ identical single-species problems coupled
    only through the self-averaging quantities $m$ and $C$.
    
    The quadratic term in $X$ is decoupled with a Hubbard-Stratonovich field $\eta(t)$
    whose correlator is fixed by $C$. After integrating out $i\hat N$, the effective
    Langevin equation for a representative species reads
    \begin{equation}
    	\dot N=rN+D-\frac{r}{K}N\big(\mu m(t)+\sigma_\alpha\eta(t)\big)
    	+\sigma\varphi(N)\xi(t),
    	\label{eq:langevin}
    \end{equation}
    with $\langle\eta(t)\eta(s)\rangle=\sigma_\alpha^{2}(r/K)^{2}C(t,s)$ and
    $\langle\xi(t)\xi(s)\rangle=\delta(t-s)$.
    
    \paragraph{Markov approximation}
    Eq.~\eqref{eq:langevin} contains a coloured noise whose correlation time is set
    by the community relaxation time. Replacing $\eta(t)$ by a white noise of matching
    strength, $\langle\eta(t)\eta(s)\rangle\simeq\Gamma\delta(t-s)$ with
    $\Gamma=\sigma_\alpha^{2}(r/K)^{2}\langle N^{2}\rangle$, gives the Markovian
    effective process
    \begin{equation}
    	dN=\Big[\tilde rN+D-\frac{r\alpha_0}{K}N^{2}\Big]dt
    	+\sqrt{\sigma^{2}\varphi^{2}(N)+AN^{2}}\;dW,
    	\label{eq:effSM}
    \end{equation}
    with $\tilde r=r(1-\mu m/K)$ and
    \begin{equation}
    	A=\sigma_\alpha^{2}\Big(\frac{r}{K}\Big)^{2}\langle N^{2}\rangle .
    	\label{eq:ASM}
    \end{equation}
    Here we have written the intraspecific coefficient explicitly as $\alpha_0$, which
    provides the saturation that cuts off the large-abundance tail. The Markov
    approximation is exact for the stationary distribution when the noise correlation
    time is short compared with the relaxation time of $N$; it becomes inaccurate only
    in the immediate vicinity of the transition, where the boundary layer slows down.
    \section{Exact stationary distribution}\label{Appendix2}
     For the one-dimensional It\^o process
     $dN=f(N)dt+g(N)dW$ the stationary density is
     \begin{equation}
     	P_{\rm st}(N)=\frac{\mathcal{N}}{g^{2}(N)}
     	\exp\Big(2\int^{N}\frac{f(x)}{g^{2}(x)}dx\Big),
     	\label{eq:fp}
     \end{equation}
     with $f(N)=\tilde rN+D-cN^{2}$, $c=r\alpha_0/K$, and
     $g^{2}(N)=\sigma^{2}\varphi^{2}(N)+AN^{2}$.
     
     For $0<N<1$ we have $g^{2}=N(AN+\sigma^{2})$ and
     \begin{equation}
     	\frac{f}{g^{2}}=\frac{D}{\sigma^{2}}\frac{1}{N}
     	+\frac{\tilde r-AD/\sigma^{2}}{AN+\sigma^{2}}
     	-\frac{cN}{AN+\sigma^{2}} .
     \end{equation}
     Integrating,
     \begin{equation}
     	2\int^{N}\frac{f}{g^{2}}dx
     	=a\ln N+\Lambda_1\ln(AN+\sigma^{2})-\frac{2c}{A}N,
     	\qquad
     	\Lambda_1=2\Big[\frac{\tilde r-AD/\sigma^{2}}{A}+\frac{c\sigma^{2}}{A^{2}}\Big],
     \end{equation}
     so that
     \begin{equation}
     	P_{<}(N)=\mathcal{N}_1\,N^{a-1}\,(AN+\sigma^{2})^{\Lambda_1-1}
     		\exp\!\Big(-\frac{2c}{A}N\Big),\qquad 0<N<1,
     	\label{eq:small}
     \end{equation}
     with $a=2D/\sigma^{2}$.
     
     For $N\ge1$ we have $g^{2}=AN^{2}+\sigma^{2}$ and
     \begin{equation}
     	\int^{N}\frac{f}{g^{2}}dx
     	=\frac{\tilde r}{2A}\ln(AN^{2}+\sigma^{2})
     	+\frac{D}{\sqrt{A}\sigma}\arctan\frac{\sqrt{A}N}{\sigma}
     	-\frac{c}{A}N+\frac{c\sigma}{A^{3/2}}\arctan\frac{\sqrt{A}N}{\sigma},
     \end{equation}
     hence
     \begin{equation}
     	P_{>}(N)=\mathcal{N}_2\,(AN^{2}+\sigma^{2})^{\tilde r/A-1}
     		\exp\!\Big[\Big(\frac{2D}{\sqrt{A}\sigma}+\frac{2c\sigma}{A^{3/2}}\Big)
     		\arctan\frac{\sqrt{A}N}{\sigma}-\frac{2c}{A}N\Big],\qquad N\ge1.
     	\label{eq:large}
     \end{equation}
     The two constants are related by continuity at $N=1$, and the overall normalization
     fixes the remaining one.
     
     \paragraph{Asymptotics.}
     As $N\to0$, $(AN+\sigma^{2})^{\Lambda_1-1}\to\sigma^{2(\Lambda_1-1)}$ and
     $\exp(-2cN/A)\to1$, so
     \begin{equation}
     	P_{\rm st}(N)\simeq\mathcal{N}'\,N^{a-1},\qquad N\to0,
     	\label{eq:tailSM}
     \end{equation}
     which is Eq.~(6) of the main text. As $N\to\infty$,
     $P_{>}\sim N^{2\tilde r/A-2}\exp(-2cN/A)$, i.e.\ a power law with exponent
     $2\tilde r/A-2$ followed by an exponential cutoff at
     $N\sim A/(2c)=AK/(2r\alpha_0)$.
     
     \paragraph{Self-consistency.}
     The parameters $m=\langle N\rangle$ and $\langle N^{2}\rangle$ in
     $\tilde r$ and $A$ are obtained from
     \begin{equation}
     	m=\int_0^\infty N P_{\rm st}dN,\qquad
     	\langle N^{2}\rangle=\int_0^\infty N^{2}P_{\rm st}dN,
     \end{equation}
     which we solve by fixed-point iteration. In the numerical comparisons of the main
     text we use the local form of the boundary layer, Eq.~\eqref{eq:tail}, whose
     validity requires only $N\ll\sigma^{2}/A$; this is the regime probed by the
     simulations.   
     \section{Feller classification of the boundary} \label{Appendix3}   
     Near $N=0$ the process \eqref{eq:eff} reduces to
     \begin{equation}
     	d N=(D+\tilde rN)dt+\sigma\sqrt{N}dW .
     \end{equation}
     For this diffusion the scale density is
     $s'(N)=\exp(-2\int^{N}(D+\tilde rx)/(\sigma^{2}x)dx)
     \propto N^{-a}e^{-2\tilde rN/\sigma^{2}}$, and the boundary $N=0$ is accessible
     if and only if $\int_0 s'(N)dN<\infty$, i.e.\ $a<1$~\cite{Feller1951,Karlin1981}.
     At $a=1$ the two regimes meet at $\sigma_c=\sqrt{2D}$. The criterion involves only
     $D$ and $\sigma$ because all interaction terms vanish linearly at the origin; this is
     the origin of the universality of $\sigma_c$.
     
    \section{Methods}  \label{Appendix4} 
    \subsection{Model and numerical integration}
    We integrate Eq.~\eqref{eq:model} with the Euler-Maruyama scheme in the It\^o
    convention. At each step, the drift of species $i$ is
    \begin{equation}
    	f_i(N)=r_iN_i\Big(1-\frac{1}{K_i}\sum_{j=1}^{S}\alpha_{ij}N_j\Big)+D_i,
    \end{equation}
    and the diffusion coefficient is $g_i=\sigma_i\varphi(N_i)$, with $\varphi(N)=\sqrt N$
    for $N<1$ and $\varphi(N)=1$ for $N\ge1$ (see Eq.~\eqref{eq:phi}). The update is
    \begin{equation}
    	N_i(t+\Delta t)=\max\Big\{N_i+f_i(N)\Delta t
    	+g_i\sqrt{\Delta t}\,\xi_i,\;0\Big\},
    \end{equation}
    where the $\xi_i$ are independent standard Gaussian random variables. We integrate to a
    final time $T$ long compared with the relaxation time of the community; the values of
    $\Delta t$ and $T$ are listed in the simulation-details section.
    
%    \subsection{Initialization and interaction matrix}
   % All species start from a common initial abundance $N_0$. The interaction matrix is drawn once per realization from $\alpha_{ij}\sim\mathcal N(\mu_0,\sigma_0^{2})$ and then held fixed (quenched) during the dynamics; self-interactions are set to   \alpha_{ii}=1$. The average over realizations is taken only when a theoretical ensemble average is required. The numerical values of $N_0$, $\mu_0$ and $\sigma_0$ are given in the simulation-details section.
    
    \subsection{Extinction criterion and surviving fraction}
    A species is declared extinct when its abundance falls below a detection threshold
    $\epsilon$. To implement the absorbing lower boundary, the drift is set to zero when
    $N_i$ falls below a small cutoff $N_{\rm cut}$; both $\epsilon$ and $N_{\rm cut}$ are
    listed in the simulation-details section. The surviving fraction is
    \begin{equation}
    	\phi=\frac{1}{S}\sum_{i=1}^{S}\Theta\big(N_i(T)-\epsilon\big),
    \end{equation}
    where $\Theta$ is the Heaviside step function; $\phi$ is measured at the final time $T$ and is the order parameter used throughout.
    
    %\subsection{Parameter scans}
    %For the phase diagram of Fig.~\ref{fig:phase} we scan the immigration rate $D_i$ and the noise strength $\sigma$ at fixed $S$. Each $(\sigma,D_i)$ point is a single realization    with a fixed interaction matrix, so that the surviving fraction is measured on the same community as $\sigma$ is varied. The higher-resolution map of Fig.~S1 uses a finer scan in the same range. The dependence on community size, Fig.~\ref{fig:phase}a, is obtained by varying $S$ at a fixed immigration rate. The critical noise amplitude    $\sigma_{50\%}$ is defined by $\phi(\sigma_{50\%})=1/2$ and extracted by linear interpolation between adjacent grid points. The ranges and the number of grid points are listed in the simulation-details section.
    
    \subsection{Single-species SAD simulations}
    For Fig.~\ref{fig:sad} we integrate the boundary-layer process
    \begin{equation}
    	dN=(D-N)dt+\sqrt N\,dW,
    \end{equation}
    which is Eq.~\eqref{eq:eff} with $\sigma=1$, $\varphi^{2}=N$ and linear decay to $D$.
    Setting $D=a/2$ gives $a=2D/\sigma^{2}$. After discarding the transient, the stationary
    density is estimated by binning $\ln N$ and compared with the exact Gamma density of
    Eq.~\eqref{eq:sad}. Because the exact density is $P(N)\propto N^{a-1}e^{-N/\theta}$ with
    $\theta=1/2$, we fit $\ln P+N/\theta$ against $\ln N$ over a window in $N$; this removes
    the exponential cutoff exactly and gives an unbiased estimate of $a-1$ even when the
    boundary layer carries little probability, where a naive $N^{a-1}$ fit would be
    dominated by shot noise in the tail. The values of $a$, $\Delta t$, $T$, the number of
    samples and the fit window are listed in the simulation-details section.
    
   % \subsection{Community simulations for the empirical SADs}
   % For Fig.~\ref{fig:global}a-b we integrateEq.~\eqref{eq:model} with the richness of each empirical community and the parameter set listed in the simulation-details section. One realization is generated per community, and the species abundances at the final time are normalized to percentages, $p_i=N_i/\sum_jN_j$, before comparison with the observed rank-abundance data. 
    
    \subsection{Analysis of the LTER arthropod data}
    For Fig.~\ref{fig:global}c-d we use the per-species abundance compilation of
    Crossley \textit{et al.}~\cite{Crossley2020}. A SAD sample is a site $\times$ locale
    $\times$ year combination containing at least $S_{\min}$ species and $N_{\min}$
    individuals; the low-abundance exponent $a_{\rm SAD}$ is the slope of $\ln F(N)$ against $\ln N$ over the lower half of the species. A time series is a site $\times$ locale $\times$ species combination with at least $Y_{\min}$ annual records and mean abundance above $\mu_{\min}$; the temporal coefficient of variation is  $\mathrm{CV}=\mathrm{SD}/\mu$, and medians over the series with $\mu\ge\mu_{\rm high}$
    are used to suppress Poisson noise. The model prediction $\mathrm{CV}^{2}=1/a+1/\mu$ is
    compared with the data by binning in $1/\mu$ and by a least-squares fit. The values of
    $S_{\min}$, $N_{\min}$, $Y_{\min}$, $\mu_{\min}$, $\mu_{\rm high}$ and the resulting sample sizes are listed in the simulation-details section.
     
     \section{Simulation details of the main text figures}  \label{Appendix5}   
     In \textbf{Figure~\ref{fig:sad}}: Single-species process $dN=(D-N)\,dt+\sqrt N\,dW$, which is Eq.~\eqref{eq:eff} with $\sigma=1$, $\varphi^2=N$, $A=0$ and linear decay to $D$; setting $D=a/2$ gives $a=2D/\sigma^2$. We use $a=0.3$, $0.5$, $0.75$, $1$, $1.5$, $2$, $3$, $4$, Euler-Maruyama with $\Delta t=10^{-3}$ and $T=10^{4}$ per $a$, retaining $\approx2\times10^{6}$ samples. Solid lines: exact Gamma density from Eq.~\eqref{eq:sad}; symbols: Euler-Maruyama simulation of the equation above. The fitted low-abundance slopes and the deviations from $a-1$ are listed in Methods.
     
     In the community parameter lists below, $r_i$, $K_i$, $D_i$ and $\sigma_i$ are the per-species values used in the simulations; all species share the same value.
     In \textbf{Figure~\ref{fig:phase}}a: $r_i=0.5$, $K_i=10^{5}$,  $D_i=0.5$, $\alpha_{ij}=\mathcal N(0.5,0.3)$ and $\alpha_{ii}=1$ ($i,j=1$,$\dots$, $S$), $S=20$, $40$, $60$, $80$, $100$. In \textbf{Figure~\ref{fig:phase}}b-c: $r_i=0.5$, $K_i=10^{5}$, $D_i=0.05$--$1.00$ in steps of $0.05$ and $\sigma_i=0$--$4$, $\alpha_{ij}=\mathcal N(0.5,0.3)$ and $\alpha_{ii}=1$ ($i,j=1$,$\dots$, $S$), $S=80$. \textbf{Figure~\ref{fig:phase}}d: $\sigma_{50\%}$ is obtained from $\phi(\sigma_{50\%})=1/2$.  
     The simulations in Fig.~\ref{fig:phase}a-b are obtained by Eq.~\eqref{eq:model}. 
     
      In \textbf{Figure~\ref{fig:global}}a-b: $\alpha_{ii}=1$ ($i,j=1$,$\dots$, $S$). In \textbf{Figure~\ref{fig:global}}a (plankton):  $r_i=0.5$, $K_i=500$, $D_i=0.5$, $\sigma_i = 0.1$, $\alpha_{ij}=\mathcal N(0.3,0.15)$, $S=39$.
     In \textbf{Figure~\ref{fig:global}}a (bee):  $r_i=0.5$, $K_i=80$, $D_i=0.5$, $\sigma_i = 0.2$, $\alpha_{ij}=\mathcal N(0.45,0.4)$, $S=28$.
     In \textbf{Figure~\ref{fig:global}}a (bird):  $r_i=0.3$, $K_i=100$, $D_i=0.5$, $\sigma_i = 0.2$, $\alpha_{ij}=\mathcal N(0.45,0.38)$, $S=7$.
     In \textbf{Figure~\ref{fig:global}}a (mosquito):  $r_i=0.3$, $K_i=500$, $D_i=0.5$, $\sigma_i = 0.3$, $\alpha_{ij}=\mathcal N(0.4,0.35)$, $S=9$.
     In \textbf{Figure~\ref{fig:global}}b (plankton):  $r_i=0.5$, $K_i=500$, $D_i=0.5$, $\sigma_i = 0.1$, $\alpha_{ij}=\mathcal N(0.3,0.16)$, $S=43$.
     The simulations in Fig.~\ref{fig:global}a-b are obtained by Eq.~\eqref{eq:model}.      
     In \textbf{Figure~\ref{fig:global}c-d}: LTER arthropod compilation \cite{Crossley2020}: 82,776 species year records (1943-2019); 714 SAD samples ($S\ge8$, $N\ge100$); 2,202 time series ($\ge8$ years, mean $\ge1$); 948 high-mean
     series ($\mu\ge10$) used for the CV medians. $a_{\rm SAD}$ is fitted over the lower half of the species; the CV is computed across years; the fit gives $\mathrm{CV}^{2}=2.01+2.27/\mu$, compared with the model $1/a+1/\mu$ at $a=0.56$. 
 
 \newpage
   \section*{Supplemental figures}  
    \begin{figure}[ht]
   	\centering
   	\includegraphics[width=0.7\textwidth]{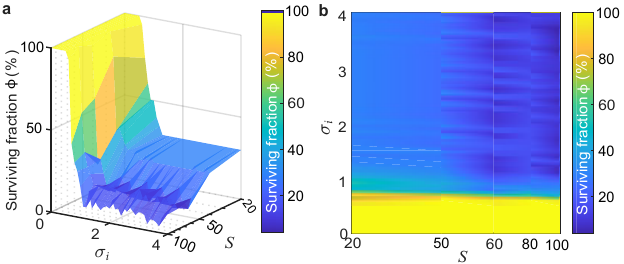}
   	\caption{(a) Surviving fraction $\phi$ on the $(S,\sigma_i)$ plane for a fixed immigration rate $D_i$, shown as a three-dimensional surface and color-coded from blue (low $\phi$) to yellow (high $\phi$). For $\sigma_i$ below the transition the community remains in the protected phase ($\phi\simeq100\%$); above it $\phi$ drops to the
   	endangered plateau ($\phi\simeq15$--$20\%$), and the transition is essentially independent of the number of species $S$. (b) The same data as a two-dimensional map; the transition is approximately horizontal, confirming that the coexistence ratio is controlled by $\sigma$ at fixed $D_i$ rather than by $S$. The irregular texture reflects finite-sample noise of the surviving fraction, which is quantized in units of $1/S$. The cross-section at fixed $D_i$ corresponds to Fig.~\ref{fig:phase}a.  Surviving fraction on the $(D_i,\sigma)$ plane uses the $21\times41$ scan described above, one realization per grid point.
   	The $(S,\sigma_i)$ map uses the same protocol with $S=20$--$100$ and $\sigma_i=0$--$4$.}
   	\label{fig:survivingS3D}
   \end{figure}

 \begin{figure}[ht]
 	\centering
 	\includegraphics[width=0.7\textwidth]{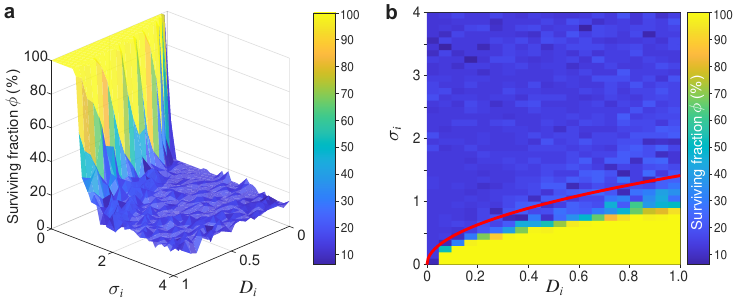}
 	\caption{(a) Surviving fraction $\phi$ on the $(D_i,\sigma_i)$ plane
 		($D_i\in[0,1]$, $\sigma_i\in[0,4]$), shown as a three-dimensional surface and
 		color-coded from blue (low $\phi$) to yellow (high $\phi$). For $\sigma_i$ below the predicted boundary $\sigma_c=\sqrt{2D_i}$, $\phi$ stays close to $100\%$; across the boundary it drops sharply to the endangered plateau $\phi\simeq10$--$15\%$, and the transition ridge follows $\sigma_i\propto\sqrt{D_i}$. (b) The same data as a two-dimensional map; the red curve is $\sigma_c=\sqrt{2D_i}$. The irregular texture reflects finite-sample noise of the surviving fraction, which is quantized in units of $1/S$. The sumulation parameters same as in Fig.~\ref{fig:phase}b.}
 	\label{fig:surviving3D}
 \end{figure}

 \newpage
 \begin{figure}[ht]
 	\centering
 	\includegraphics[width=0.9\textwidth]{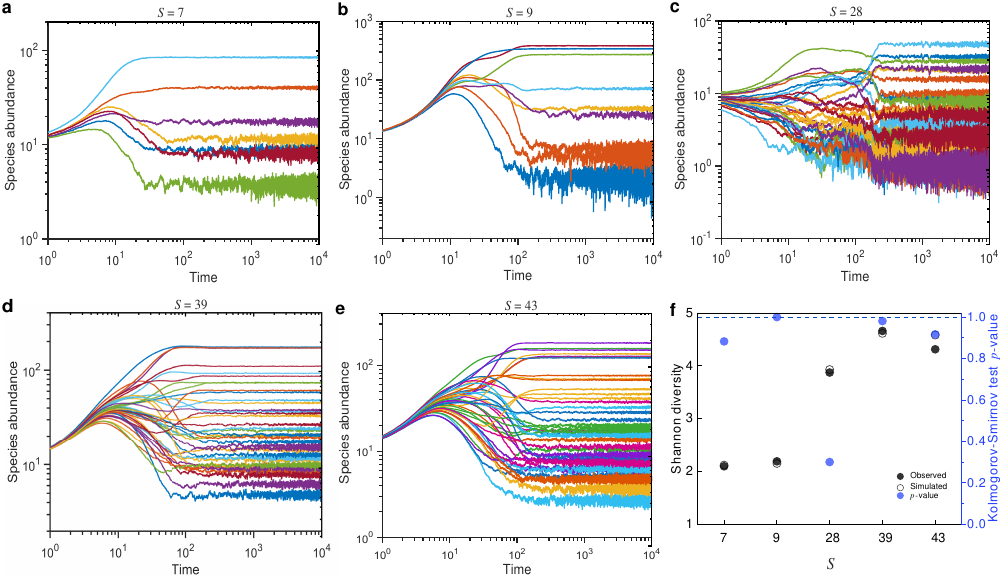}
 	\caption{Stochastic interaction enables a wide range of consumer species to coexist. (a-e) Time courses of the species abundances simulated with Eq. (1). The time series in (a-e) correspond to that shown in Fig. \ref{fig:global}a-b, respectively. (f) The Shannon diversity and K-S test (p-values) indicating whether the simulation results and the corresponding observed data come from identical distributions in Fig. \ref{fig:global}a-b, and in the K-S test, using a significance threshold of 0.05, none of the p-values indicate a statistically significant difference.}
 	\label{fig:timeseriesSM}
 \end{figure}

 \newpage
 \begin{figure}[ht]
 	\centering
 	\includegraphics[width=\textwidth]{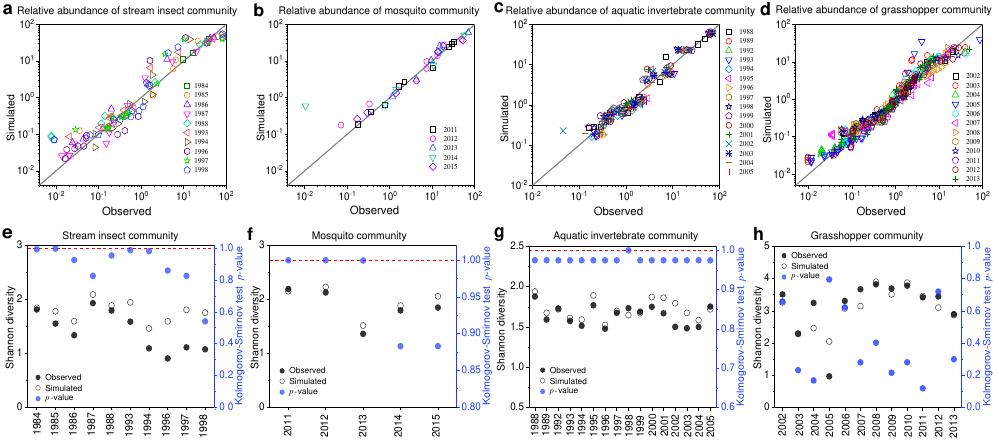}
 	\caption{Stochastic interaction illustrates the distribution pattern of the species in stream insect, mosquito, aquatic invertebrate and grasshopper communities. (a-d) A visual comparison of species distribution across the stream insect communities from 1984-1998, the mosquitos community from 2011-2015, the aquatic invertebrates community from 1988-2005, and the grasshopper communities from 2002-2013. These observed data reported in existing studies \cite{Crossley2020}, the simulated results were constructed from timestamp $t = 1.0 \times 10^5$ in the time series. (e-h) The Shannon diversity and K-S test (p-values) indicating whether the simulation results and the corresponding observed data come from identical distributions in (a-d), and in the K-S test, using a significance threshold of 0.05, none of the p-values indicate a statistically significant difference. In \textbf{Fig~\ref{fig:globalphase}}a-d: $\alpha_{ii}=1$ ($i,j=1$,$\dots$, $S$).
 	 In \textbf{Fig~\ref{fig:globalphase}}a (1984):  $r_i=0.3$, $D_i=0.5$, $K_i=1000$, $\sigma_i = 0.3$, $\alpha_{ij}=\mathcal N(0.4,0.25)$, $S=4$.
     In \textbf{Fig~\ref{fig:globalphase}}a (1985):  $r_i=0.3$, $D_i=0.5$, $K_i=1000$, $\sigma_i = 0.3$, $\alpha_{ij}=\mathcal N(0.45,0.35)$, $S$), $S=9$.
     In \textbf{Fig~\ref{fig:globalphase}}a (1986):  $r_i=0.3$, $D_i=0.5$, $K_i=1000$, $\sigma_i = 0.3$, $\alpha_{ij}=\mathcal N(0.45,0.4)$, $S=8$.
     In \textbf{Fig~\ref{fig:globalphase}}a (1987):  $r_i=0.3$, $D_i=0.5$, $K_i=1000$, $\sigma_i = 0.3$, $\alpha_{ij}=\mathcal N(0.45,0.4)$, $S=13$.
     In \textbf{Fig~\ref{fig:globalphase}}a (1988):  $r_i=0.3$, $D_i=0.5$, $K_i=1000$, $\sigma_i = 0.3$, $\alpha_{ij}=\mathcal N(0.45,0.43)$, $S=9$.
     In \textbf{Fig~\ref{fig:globalphase}}a (1993):  $r_i=0.3$, $D_i=0.5$, $K_i=1000$, $\sigma_i = 0.3$, $\alpha_{ij}=\mathcal N(0.45,0.38)$, $S=12$.
     In \textbf{Fig~\ref{fig:globalphase}}a (1994):  $r_i=0.3$, $D_i=0.5$, $K_i=1000$, $\sigma_i = 0.3$, $\alpha_{ij}=\mathcal N(0.45,0.35)$, $S=11$.
     In \textbf{Fig~\ref{fig:globalphase}}a (1996):  $r_i=0.3$, $D_i=0.5$, $K_i=500$, $\sigma_i = 0.3$, $\alpha_{ij}=\mathcal N(0.35,0.5)$, $S=14$.
     In \textbf{Fig~\ref{fig:globalphase}}a (1997):  $r_i=0.3$, $D_i=0.5$, $K_i=500$, $\sigma_i = 0.3$, $\alpha_{ij}=\mathcal N(0.5,0.45)$, $S=13$.
     In \textbf{Fig~\ref{fig:globalphase}}a (1993):  $r_i=0.3$, $D_i=0.5$, $K_i=500$, $\sigma_i = 0.3$, $\alpha_{ij}=\mathcal N(0.5,0.5)$, $S=14$.
      In \textbf{Fig~\ref{fig:globalphase}}b-c:  $r_i=0.3$, $D_i=0.5$, $K_i=500$, $\sigma_i = 0.3$.     
     In \textbf{Fig~\ref{fig:globalphase}}b (2011): $\alpha_{ij}=\mathcal N(0.4,0.35)$, $S=9$. 
     In \textbf{Fig~\ref{fig:globalphase}}b (2012):$\alpha_{ij}=\mathcal N(0.4,0.33)$, $S=8$. 
     In \textbf{Fig~\ref{fig:globalphase}}b (2013): $\alpha_{ij}=\mathcal N(0.55,0.4)$, $S=6$. 
     In \textbf{Fig~\ref{fig:globalphase}}b (2014): $\alpha_{ij}=\mathcal N(0.45,0.5)$, $S=7$. 
     In \textbf{Fig~\ref{fig:globalphase}}b (2015): $\alpha_{ij}=\mathcal N(0.5,0.4)$, $S=7$.
     In \textbf{Fig~\ref{fig:globalphase}}c (1988): $\alpha_{ij}=\mathcal N(0.5,0.4)$, $S=10$.
     In \textbf{Fig~\ref{fig:globalphase}}c (1989): $\alpha_{ij}=\mathcal N(0.5,0.45)$, $S=10$.
     In \textbf{Fig~\ref{fig:globalphase}}c (1992): $\alpha_{ij}=\mathcal N(0.5,0.43)$, $S=10$.
     In \textbf{Fig~\ref{fig:globalphase}}c (1993): $\alpha_{ij}=\mathcal N(0.5,0.48)$, $S=10$.
     In \textbf{Fig~\ref{fig:globalphase}}c (1994): $\alpha_{ij}=\mathcal N(0.5,0.49)$, $S=10$.
     In \textbf{Fig~\ref{fig:globalphase}}c (1995): $\alpha_{ij}=\mathcal N(0.45,0.48)$, $S=10$.
     In \textbf{Fig~\ref{fig:globalphase}}c (1996): $\alpha_{ij}=\mathcal N(0.55,0.5)$, $S=10$.
     In \textbf{Fig~\ref{fig:globalphase}}c (1997): $\alpha_{ij}=\mathcal N(0.6,0.4)$, $S=10$.
     In \textbf{Fig~\ref{fig:globalphase}}c (1998): $\alpha_{ij}=\mathcal N(0.6,0.42)$, $S=10$.
     In \textbf{Fig~\ref{fig:globalphase}}c (1999): $\alpha_{ij}=\mathcal N(0.6,0.41)$, $S=10$.
     In \textbf{Fig~\ref{fig:globalphase}}c (2000): $\alpha_{ij}=\mathcal N(0.4,0.4)$, $S=10$.
     In \textbf{Fig~\ref{fig:globalphase}}c (2001): $\alpha_{ij}=\mathcal N(0.45,0.39)$, $S=10$.
     In \textbf{Fig~\ref{fig:globalphase}}c (2002): $\alpha_{ij}=\mathcal N(0.5,0.4)$, $S=10$.
     In \textbf{Fig~\ref{fig:globalphase}}c (2003): $\alpha_{ij}=\mathcal N(0.5,0.45)$, $S=10$.
     In \textbf{Fig~\ref{fig:globalphase}}c (2004): $\alpha_{ij}=\mathcal N(0.55,0.47)$, $S=10$.
     In \textbf{Fig~\ref{fig:globalphase}}c (2005): $\alpha_{ij}=\mathcal N(0.5,0.43)$, $S=10$. In \textbf{Fig~\ref{fig:globalphase}}c (2000): $\alpha_{ij}=\mathcal N(0.4,0.4)$, $S=10$. 
     In \textbf{Fig~\ref{fig:globalphase}}d (2002):  $r_i=0.3$, $D_i=0.5$, $K_i=350$, $\sigma_i = 0.3$, $\alpha_{ij}=\mathcal N(0.45,0.35)$, $S=36$.  
     In \textbf{Fig~\ref{fig:globalphase}}d (2003):  $r_i=0.3$, $D_i=0.5$, $K_i=4000$, $\sigma_i = 0.3$, $\alpha_{ij}=\mathcal N(0.4,0.3)$, $S=32$. 
     In \textbf{Fig~\ref{fig:globalphase}}d (2004):  $r_i=0.3$, $D_i=0.5$, $K_i=2000$, $\sigma_i = 0.3$, $\alpha_{ij}=\mathcal N(0.4,0.28)$, $S=43$. 
     In \textbf{Fig~\ref{fig:globalphase}}d (2005):  $r_i=0.5$, $D_i=0.5$, $K_i=1000$, $\sigma_i = 0.3$, $\alpha_{ij}=\mathcal N(0.6,0.5)$, $S=32$.
     In \textbf{Fig~\ref{fig:globalphase}}d (2006):  $r_i=0.3$, $D_i=0.5$, $K_i=800$, $\sigma_i = 0.3$, $\alpha_{ij}=\mathcal N(0.4,0.3)$, $S=34$.  
     In \textbf{Fig~\ref{fig:globalphase}}d (2007):  $r_i=0.3$, $D_i=0.5$, $K_i=400$, $\sigma_i = 0.3$, $\alpha_{ij}=\mathcal N(0.4,0.3)$, $S=35$.
     In \textbf{Fig~\ref{fig:globalphase}}d (2008):  $r_i=0.3$, $D_i=0.5$, $K_i=400$, $\sigma_i = 0.3$, $\alpha_{ij}=\mathcal N(0.4,0.3)$, $S=33$. 
     In \textbf{Fig~\ref{fig:globalphase}}d (2009):  $r_i=0.3$, $D_i=0.5$, $K_i=500$, $\sigma_i = 0.3$, $\alpha_{ij}=\mathcal N(0.4,0.3)$, $S=31$.
     In \textbf{Fig~\ref{fig:globalphase}}d (2010):  $r_i=0.3$, $D_i=0.5$, $K_i=600$, $\sigma_i = 0.3$, $\alpha_{ij}=\mathcal N(0.4,0.3)$, $S=35$. 
     In \textbf{Fig~\ref{fig:globalphase}}d (2011):  $r_i=0.3$, $D_i=0.5$, $K_i=550$, $\sigma_i = 0.3$, $\alpha_{ij}=\mathcal N(0.4,0.32)$, $S=31$. 
     In \textbf{Fig~\ref{fig:globalphase}}d (2012):  $r_i=0.3$, $D_i=0.5$, $K_i=650$, $\sigma_i = 0.3$, $\alpha_{ij}=\mathcal N(0.4,0.32)$, $S=28$. 
     In \textbf{Fig~\ref{fig:globalphase}}d (2013):  $r_i=0.3$, $D_i=0.5$, $K_i=1500$, $\sigma_i = 0.3$, $\alpha_{ij}=\mathcal N(0.4,0.3)$, $S=28$.}
 	\label{fig:globalphase}
 \end{figure}       
 
\end{document}